\documentclass[aps,prl,reprint,superscriptaddress,amsmath,amssymb,longbibliography]{revtex4-2}

\usepackage{graphicx}% Include figure files
\usepackage{epstopdf}
\usepackage{dcolumn}% Align table columns on decimal point
\usepackage{bm}% bold math
\usepackage[utf8]{inputenc}
\usepackage[T1]{fontenc}
\usepackage{mathptmx}
\usepackage{etoolbox}
\usepackage[normalem]{ulem}  
\usepackage{cancel} 
\usepackage{xcolor}
\usepackage{url}
\usepackage[colorlinks]{hyperref}
\hypersetup{
  colorlinks=true,
  linkcolor=blue,
  citecolor=blue,
  urlcolor=blue
}
\DeclareRobustCommand{\deleted}[1]{\begingroup\color{blue}%
  \hypersetup{linkcolor=blue,citecolor=blue,urlcolor=blue}#1\endgroup}

\renewcommand{\section}[1]{{\par\it #1.---}\ignorespaces}

\begin{document}

\preprint{APS/123-QED}

\title{Bath-Engineering Technique for Non-Markovian Open Quantum Dynamics at Finite Temperatures}

\author{Rong-Hang Chen}
\affiliation{Beijing Computational Science Research Center, Beijing 100193, China}
\affiliation{School of Physics and Astronomy, Beijing Normal University, and Key Laboratory of Multiscale Spin Physics (Beijing Normal University), Ministry of Education, Beijing 100875, China}

\author{Xin Ge}
\affiliation{School of Physics and Astronomy, Beijing Normal University, and Key Laboratory of Multiscale Spin Physics (Beijing Normal University), Ministry of Education, Beijing 100875, China}

\author{Shuang-Quan Ma}
\affiliation{School of Physics and Astronomy, Beijing Normal University, and Key Laboratory of Multiscale Spin Physics (Beijing Normal University), Ministry of Education, Beijing 100875, China}

\author{Wen Yang}
\affiliation{Beijing Computational Science Research Center, Beijing 100193, China}

\author{Qing Ai}
\thanks{Electronic mail: aiqing@bnu.edu.cn}
\affiliation{School of Physics and Astronomy, Beijing Normal University, and Key Laboratory of Multiscale Spin Physics (Beijing Normal University), Ministry of Education, Beijing 100875, China}

\date{\today}% It is always \today, today,

\begin{abstract}
Accurate and efficient simulation of open quantum systems at finite temperatures remains challenging in the presence of strong system-bath coupling and long-time environmental memory. We propose the bath-engineering technique (BET) for bosonic environments at finite temperatures by constructing correlated real random noises and deterministic local terms whose ensemble-averaged evolution reproduces the bath influence functional. Transfer tensors extracted from the short-time dynamical maps by the BET extend the convergent dynamics to longer times under the finite-time-memory approximation. Each random realization is described by a non-Hermitian Hamiltonian which admits a unitary evolution using one ancillary qubit and postselection. We benchmark the BET against the numerically-exact hierarchical equations of motion (HEOM) and reproduce the measured low-frequency dephasing and high-frequency energy relaxation in a superconducting flux qubit. We further show that different microscopic sources of noises can yield the same dephasing signatures, indicating that the measured dependence on the flux bias determines an effective flux-like noise spectrum but not its unique microscopic origin. Compared with the HEOM, since the BET avoids the hierarchy of auxiliary density operators due to the complex spectral density, it may require significantly-fewer auxiliary resources when many exponential components are needed in the bath correlation function.
\end{abstract}

\maketitle

%\tableofcontents

\section{Introduction}
Quantum systems interact with their surrounding environments, making the study of open quantum dynamics essential to quantum science and technology \cite{Breuer2016RMP}. Open quantum systems play important roles in quantum optics \cite{Campaioli2024PRXQ, Manzano2016SR}, quantum biology \cite{Mohseni2008JCP, Slocombe2022CP, Lambert2013NP, Cai2010PRL, Kominis2009PRE, Gauger2011PRL}, quantum chemistry \cite{Dan2025JCTC, Tanimura2020JCP, Bai2024ACR, Jankovic2023JCP} and quantum technologies \cite{Landi2024PRXQ, Wang2025PRXQ, Van2022PRL, Tsang2013NJP, Alipour2014PRL, Saleem2023PRA, Chin2012PRL, liu2011NP, Demkowicz2017PRX, Eleuch2017PRA, Wang2023PRR, Kato2015JCP, Newman2017PRE, Paladino2014PRL, Shabani2014PRL}. Finite temperature, strong system-bath coupling, and long-time environmental memory make accurate and efficient simulation challenging for both classical and quantum approaches \cite{Strathearn2018NC,Tamascelli2019PRL,Mostame2012NJP, Xu2026RMP}.

Lindblad-form quantum master equations provide an efficient description of open quantum dynamics \cite{Gao1998PRB, Jager2022PRL, Nathan2020PRB, Merkli2022Quantum, Alipour2020PRX, Vadimov2021PRB}, but generally can not capture long-time bath memory and may become inaccurate at strong system-bath coupling. The hierarchical equations of motion (HEOM) provides an accurate treatment of non-Markovian dynamics \cite{Shi2009JCP, Ishizaki2009PNAS, Tanimura2020JCP, Ikeda2020JCP, Ke2023JCP, Batge2022PRB, Kim2022PRA, Batge2021PRB, Lambert2023PRR, Johansson2012CPC, JRJohansson2013CPC, Tanimura1989JPSJ}, but the number of auxiliary density operators increases rapidly with the hierarchy depth and the number of exponential components in the bath correlation function. Long-time simulations also require that these operators be evolved over additional time steps \cite{Strumpfer2012JCTC}. Direct stochastic simulations avoid explicitly treating the environmental degrees of freedom, but statistical errors can grow rapidly at long times, significantly increasing the number of random trajectories required for convergence \cite{Yan2015PRA, Zhou2005EPL, shao2004JCP, Stockburger1998PRL, Shao2006CP, Stockburger2002PRL,Diosi1998PRA,Strunz1999PRL,Suess2014PRL,Wiedmann2016PRA}. Quantum algorithms can simulate Lindblad evolution and more general nonunitary processes \cite{Delgado2025CR, Wang2023JCTC, Yu2025PRL, Ding2024PRXQuantum, Borras2025PRR, Garcia2020NPJ, Schlimgen2021PRL, Kamakari2022PRXQuantum, Barreiro2011Nature,Su2020PRA}, but implementing non-Markovian dynamics at finite temperatures still remains challenging.

Previous studies employ the bath-engineering technique (BET) to simulate open quantum dynamics in the high-temperature limit by using real random noise \cite{Soare2014PRA, Soare2014NP, Zhen2016PRA, Long2022PRL}. At finite temperatures, the bath correlation function is generally complex, with its real and imaginary parts describing fluctuations and dissipation, respectively. Both contributions should be recovered to reproduce the complete bath influence functional. We therefore construct two correlated real random noises and deterministic local terms whose ensemble-averaged evolution reproduces the influence functional at finite temperatures without explicitly introducing the environmental degrees of freedom.

In this Letter, we propose the BET for non-Markovian baths at finite temperatures. The auto-correlations and cross-correlations of two real random noises, together with local compensation terms, reproduce the complete Feynman--Vernon influence functional. We extract the transfer tensors from the short-time dynamical maps by the BET to extend the convergent dynamics under the finite-time-memory approximation \cite{Cerrillo2014PRL}. Through vectorization, each random trajectory is described by a non-Hermitian Hamiltonian which can be embedded into a unitary evolution using one ancillary qubit and postselection. We compare its requirement of resources with that of the numerically-exact HEOM and benchmark the accuracy of the BET. Applied to a superconducting flux qubit, the BET reproduces the measured low-frequency dephasing and high-frequency energy relaxation, including the characteristic dependence on the flux bias. We further show that different microscopic sources of noises can produce the same dephasing signatures. The measured dependence on the flux bias therefore constrains an effective flux-like noise spectrum but does not uniquely identify its microscopic origin.

\begin{figure}[htb]
	\centering
	\includegraphics[width= 8.5 cm]{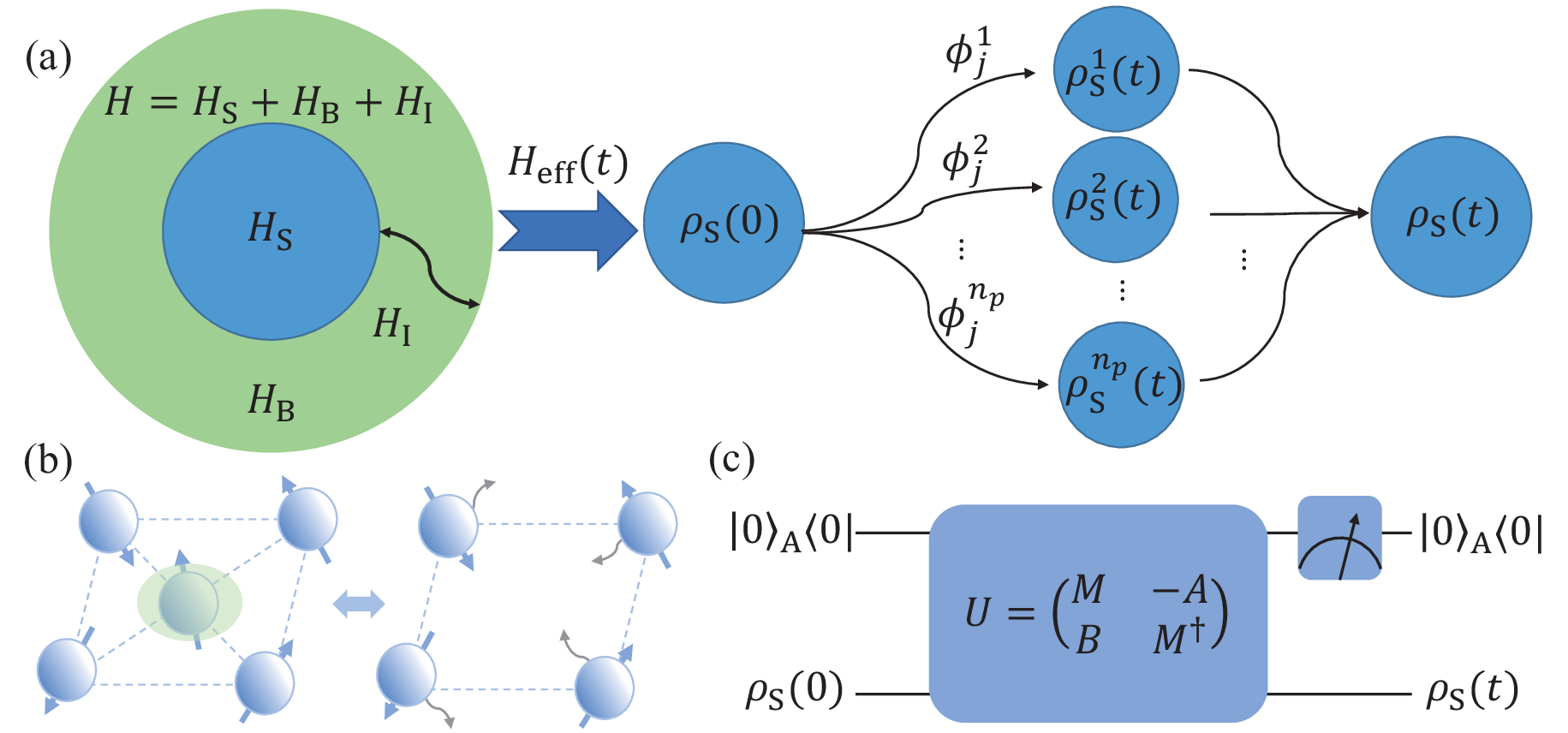}
	\caption{Schematic of simulating open quantum dynamics using the BET. (a) By the BET, we use the ensemble average to mimic the bath. (b) Using one ancilla qubit at the center (left), we realize the time evolution of a non-Hermitian Hamiltonian for a four-qubit system (right). (c) A circuit for implementing the evolution of a non-Hermitian Hamiltonian.}\label{simulation}
\end{figure}

\section{BET Method} As shown in Fig.~\ref{simulation}(a), the interactions between the system and the bath lead to decoherence. In quantum simulation, we can inject artifical noises to model the effects of the bath with high accuracy. The BET has been successfully realized in simulating open quantum systems in the high-temperature limit by trapped ions and nuclear magnetic resonance~\cite{Soare2014PRA, Soare2014NP, Zhen2016PRA}. In this Letter, we construct a noise Hamiltonian to simulate open quantum systems at finite temperatures.
We consider a system linearly coupled to a bath of harmonic oscillators with the Hamiltonian \cite{Breuer2002book}
\begin{align}
    H = H_\text{S} + \sum_k \omega_k a_k^\dagger a_k + Q\sum_k g_k (a_k + a_k^\dagger),
\end{align}
where $H_\text{S}$ is the system Hamiltonian, $a_k^\dagger$ is the creation operator of $k$th bath mode with frequency $\omega_k$, $Q$ is the coupling operator of the system with $g_k$ the coupling strength to the $k$th bath mode. The bath correlation function $C(t) = C_{\rm R}(t)+iC_{\rm I}(t)$, which determines the open quantum dynamics, reads \cite{Tamascelli2018PRL}
\begin{align}\label{eq:tcf}
    C(t) =& \int_0^\infty \frac{d\omega}{\pi}J(\omega)\left[\coth\left(\frac{\beta\omega}{2}\right)\cos(\omega t)-i\sin(\omega t)\right],
\end{align}
where $J(\omega)=\pi\sum_k |g_k|^2\delta(\omega-\omega_k)$ is the spectral density, $\beta=1/k_BT$ with $k_B$ and $T$ being the Boltzmann constant and the temperature, respectively. 
%In this work we use the Drude-Lorentz spectral density $J(\omega)=2\Lambda\gamma\omega/(\omega^2+\gamma^2)$.

The BET mimics the bath by random noises whose ensemble-averaged propagator reproduces the same influence functional. Defining $Q^\times\rho=Q\rho-\rho Q$ and $Q^\circ\rho=Q\rho+\rho Q$, in the interaction picture, the random-noise Liouvillian reads
\begin{align}
    \tilde {\mathcal{L}}_\beta(t)=-i\beta_1(t)\tilde Q^\times+\beta_2(t)\tilde Q^\circ-\frac{b}{2}\left(\tilde Q^\circ\right)^2+\frac{a}{2}\left(\tilde Q^\times\right)^2 ,
\end{align}
where $\tilde Q=e^{-iH_{\rm S}t}Qe^{iH_{\rm S}t}$, $\beta_j(t)\in R~(j=1,2)$, $a$ and $b$ are determined by the following constraint ($\tau>0$)
\begin{equation}\label{constraints}
\begin{split}
    \langle\beta_1(t+\tau)\beta_1(t)\rangle &= C_{\rm R}(\tau)+a\delta(\tau), \\
    \langle\beta_1(t+\tau)\beta_2(t)\rangle &= C_{\rm I}(\tau),  \\
    \langle\beta_2(t+\tau)\beta_1(t)\rangle &=0,  \\
    \langle\beta_2(t+\tau)\beta_2(t)\rangle &= b\delta(\tau). 
\end{split}
\end{equation}
The local terms cancel their contributions to the ensemble-averaged evolution \cite{SM}. Therefore, for zero-mean Gaussian random fields satisfying these correlations, after ensemble average, $\left\langle\mathcal{T}\exp[\int_0^t \mathrm{d} s\,\mathcal{L}_\beta(s)]\right\rangle$ yields the exact Feynman-Vernon influence functional \cite{Feynman1963AP, SM}.

The noises are generated from two independent fields as
\begin{equation}
\begin{split}
    \beta_1(t)=&\int_{-\infty}^{\infty}ds\,K(t-s)\beta_2(s)+\beta_3(t), \\
    K(\tau)=&b^{-1}\theta(\tau)C_{\rm I}(\tau), \\
    \beta_2(t)=&\sum_{q=1}^{N_{\rm c}}\cos(\omega_q t+\varphi_q), \\
    \beta_3(t)=&\sum_{j=1}^{N_{\rm c}}F_j\cos(\omega_j t+\varphi_j).
\end{split}
\end{equation}
Here, $\theta(\tau)$ is the step function, $\varphi_q$ and $\varphi_j$ are independent random variables uniformly sampled in $[0,2\pi)$. The noise strength is $b=\pi/2\omega_0$ with $\omega_0$ ($\omega_{\rm c}=N_{\rm c}\omega_0$) the base (cutoff) frequency and $\omega_q=q\omega_0$. The amplitudes are chosen as $F_j^2=2\omega_0\mathcal{F}[D(\tau)]/\pi$, where $\mathcal{F}[D(\tau)]=\mathcal{F}[C_{\rm R}(\tau)]+a-b|\mathcal{F}[K(\tau)]|^2$ is the Fourier transform of the autocorrelation function $D(\tau)\equiv\langle\beta_3(t+\tau)\beta_3(t)\rangle$ \cite{SM}.  
%Therefore, $a$ is chosen large enough to make $D(\omega)\geq0$ over the simulated frequency window\added{, as required for the power spectrum of the real random field $\beta_3$}.

\begin{figure}[htb]
	\centering
	\includegraphics[width= 8.5 cm]{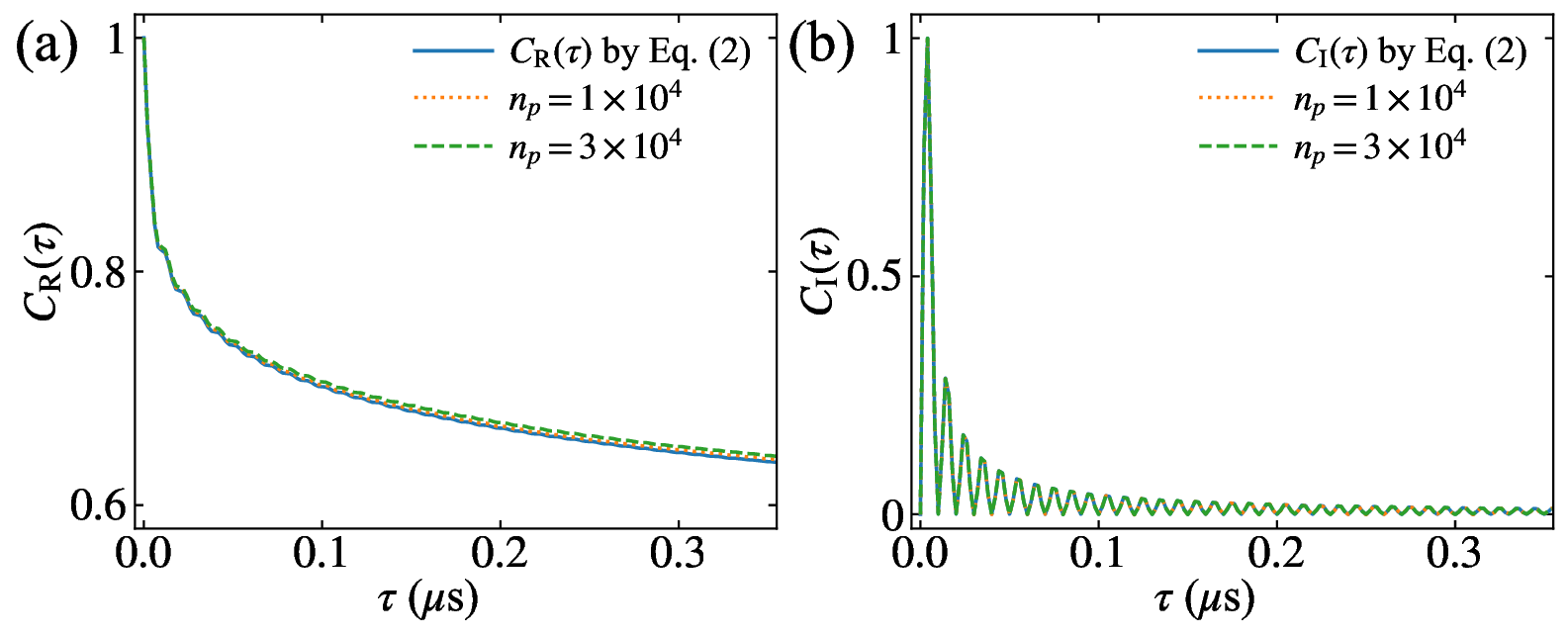}
	\caption{Comparison of normalized $C(\tau)$ by the BET and by Eq.~(\ref{eq:tcf}) as denoted by the blue solid line: (a) $C_{\rm R}(\tau)$, (b) $C_{\rm I}(\tau)$. The green dashed (orange dotted) line is obtained by the BET with $n_p=3\times10^4$ ($n_p=10^4$). The parameters are $\Delta = 2 \pi \times 5.445$~GHz, $I_{\rm p} = 0.16~\mu$A, $\Phi_0 = 2.0678 \times 10^{-15}$~Wb, $T=20$~mK \cite{Yoshihara2006PRL}.}\label{fig2}
\end{figure}

For a system with $N_q$ qubits, vectorization requires a $2N_q$-qubit register. After vectorizing the density matrix $\rho$ as $|\rho\rangle\rangle$, $Q^\times$ and $Q^\circ$ become respectively $Q_{\rm L}-Q_{\rm R}$ and $Q_{\rm L}+Q_{\rm R}$, where $Q_{\rm L}=Q\otimes I$ and $Q_{\rm R}=I\otimes Q^{\rm T}$. For the $r$th random-noise realization, the dynamics is determined by $i\partial_t|\rho\rangle\rangle=H_\mathrm{eff}(t)|\rho\rangle\rangle$ with
\begin{align}
H_\mathrm{eff}^{r}(t)=& H_{\mathrm{S}}^{\rm L}-H_{\mathrm{S}}^{\rm R}+\beta_1^{r}(t)(Q_{\rm L}-Q_{\rm R})+i\beta_2^{r}(t)(Q_{\rm L}+Q_{\rm R}) \nonumber \\
    &-\frac{ib}{2}(Q_{\rm L}+Q_{\rm R})^2+\frac{ia}{2}(Q_{\rm L}-Q_{\rm R})^2.
\end{align}
Since $H_\mathrm{eff}^{r}(t)$ contains random-noise terms, we average over $n_p$ trajectories to obtain the open quantum dynamics, as shown in Fig.~\ref{simulation}(b).
We compare the correlation function obtained by the ensemble average with the target by Eq.~(\ref{eq:tcf}). As shown in Fig.~\ref{fig2}, the correlation functions obtained by the BET approach the target as $n_p$ increases.

%\added{Accurate long-time propagation remains computationally demanding for non-Markovian open-system methods. In HEOM, a fixed hierarchy truncation retains a fixed set of auxiliary density operators, but all retained auxiliary density operators must be propagated at every integration step. Extending the final time $T_{\mathrm f}$ at fixed time step $\Delta t$ increases the step count $N_t=T_{\mathrm f}/\Delta t$ and the total propagation cost \cite{Strumpfer2012JCTC,Tanimura2020JCP}. Stochastic formulations avoid explicit propagation of the bath degrees of freedom, but finite-ensemble convergence can also become increasingly demanding at longer propagation times \cite{Yan2015PRA,Wiedmann2016PRA}. For longer BET evolution times, maintaining a fixed statistical precision can likewise require increasingly demanding random-noise ensemble sampling.}
\section{Long-time BET dynamics}
To reduce the accumulated error when propagating the dynamics to the steady state, we follow the construction of transfer tensors $M_n$s by transforming the dynamical maps $\epsilon_n$s by the BET in the short-time regime~\cite{Cerrillo2014PRL}. Let $U_{\beta}^{r}(t_n)$ denote the propagator generated by $H_{\mathrm{eff}}^{r}(t_n)$ for the $r$th random realization. At the discretized times $t_n=n\Delta t$, the dynamical maps $\epsilon_n$s are obtained by averaging over $n_p$ realizations, with $\epsilon_0=I$. The corresponding transfer tensors $M_n$s are constructed recursively as
\begin{equation}\label{bet-memory-maps}
\begin{aligned}
    \epsilon_n &= \frac{1}{n_p}\sum_{r=1}^{n_p}U_{\beta}^{r}(t_n),
    \qquad t_n=n\Delta t, \\
    M_1 &= \epsilon_1, \\
    M_n &= \epsilon_n-\sum_{k=1}^{n-1}M_k\epsilon_{n-k},\qquad n\geq2.
\end{aligned}
\end{equation}
$\epsilon_n$ describe the evolution from the initial state, while $M_n$s encode the correlations between different time steps. 
Assuming time-translational invariance and a finite memory time, the dynamics can be encoded in a finite set of transfer tensors $\{M_k,~k=1,\ldots,K\}$ and propagated beyond the short-time BET simulation according to
\begin{equation}\label{bet-memory-propagation}
    x_n\simeq\sum_{k=1}^{K}M_kx_{n-k},\qquad
    \tau_{\mathrm{mem}}=K\Delta t,\quad n>K,
\end{equation}
where $x_n=|\rho(t_n)\rangle\rangle$. The memory cutoff $K$ is chosen from the decay of $M_n$s and the convergence of $x_n$s~\cite{SM}.

\section{Numerical results}
Superconducting flux qubits provide a useful experimental benchmark for the BET because $1/f$ low-frequency flux noise causes dephasing, while noise near the qubit transition frequency induces energy relaxation \cite{Yoshihara2006PRL, Bylander2011NP, Rower2023PRL}. At low temperatures, the long-lived correlations of $1/f$ noise can make the HEOM simulations computationally demanding because the bath correlation function may require many exponential terms for convergence, significantly increasing the number of auxiliary density operators \cite{Chen2026PRB, Krug2023EPJST, Xu2022PRL, Moix2013JCP}. The BET avoids constructing this hierarchy. We simulate free-induction decay (FID), echo decay, and energy relaxation at different flux biases, described by the dephasing rates $\Gamma_{\varphi F}^g$ and $\Gamma_{\varphi E}^g$ and the relaxation rate $\Gamma_1$ \cite{Yoshihara2006PRL}.

In the persistent-current basis, the effective Hamiltonian of the flux qubit is
$H_0 = -{\epsilon}/{2}\,\sigma_z-{\Delta}/{2}\,\sigma_x$,
where $\sigma_i$ ($i=x,y,z$) are Pauli operators, $\Delta$ and $\epsilon=2I_p\Phi_0(n_\phi-n_\phi^*)$ are respectively the tunnel splitting and the energy bias between the two states with opposite persistent currents. Here, $I_p$ is the persistent current along the qubit loop and $n_\phi=\Phi_{\mathrm{ex}}/\Phi_0$ is the normalized external flux, with $\Phi_{\mathrm{ex}}$ the applied magnetic flux and $\Phi_0$ the flux quantum. The superconducting quantum interference device (SQUID) bias current $I_b$ also affects the flux bias through $n_\phi^*(I_b)=0.5- \Phi_{I_b}/\Phi_0$. Thus, the energy splitting between the two eigenstates is $E_{01}=\sqrt{\epsilon^2+\Delta^2}$.

\begin{figure}[htb]
	\centering
	\includegraphics[width= 8.5 cm]{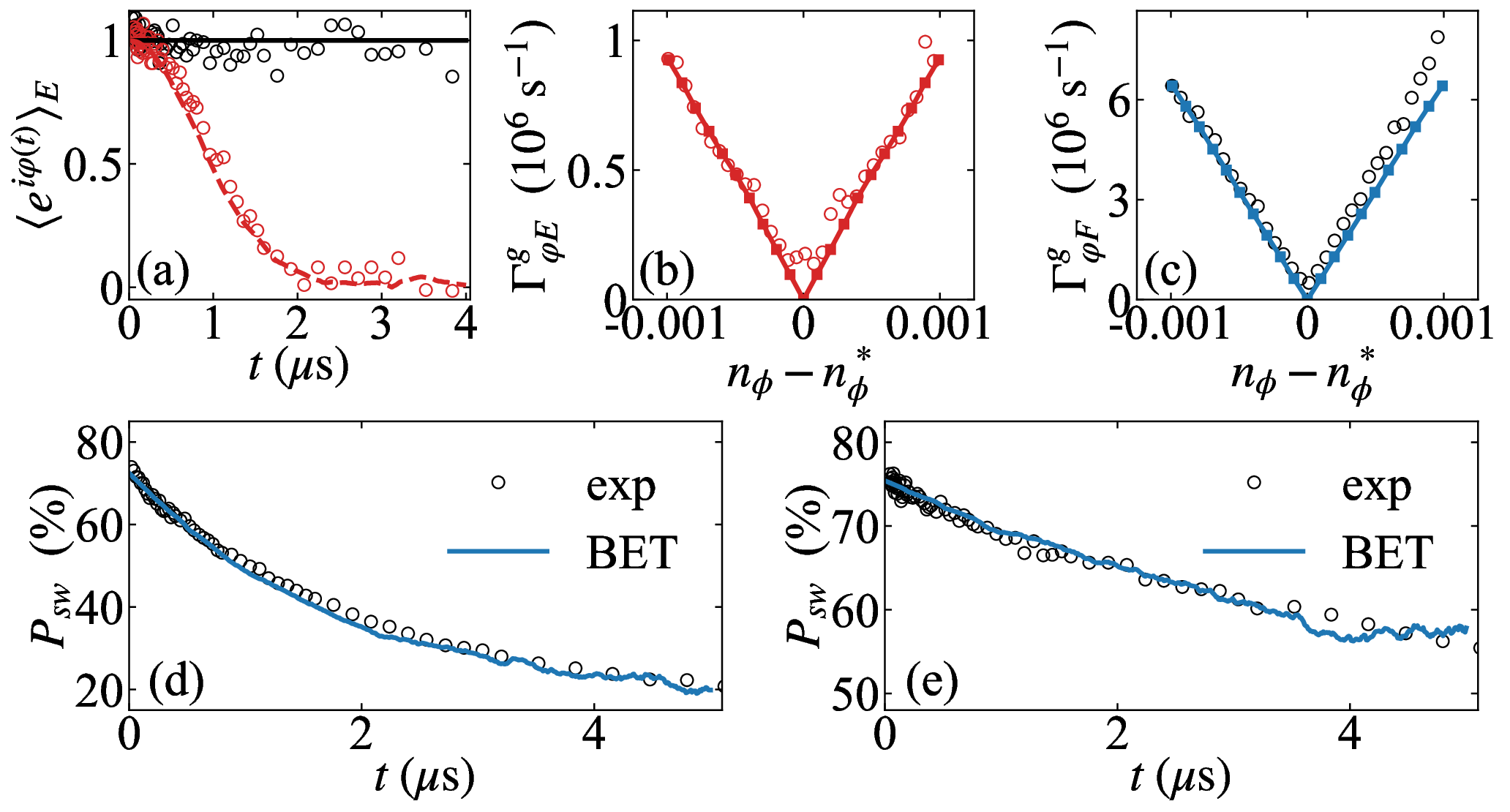}
	\caption{Decoherence of a superconducting flux qubit vs flux biases. (a) Echo dephasing component at $n_\phi=n_\phi^*$ (black circles and solid line) and $n_\phi-n_\phi^*=9\times10^{-4}$ (red circles and dashed line). (b) Gaussian echo dephasing rate $\Gamma_{\varphi E}^g$ vs $n_\phi-n_\phi^*$ (red circles and solid line). (c) Gaussian FID dephasing rate $\Gamma_{\varphi F}^g$ vs $n_\phi-n_\phi^*$ (black circles and blue solid line). (d) Energy relaxation (black circles and blue solid line). (e) Echo decay at $n_\phi=n_\phi^*$ (black circles and blue solid line). Circles represent experimental data from Ref.~\cite{Yoshihara2006PRL}, while lines show the BET results. The other parameters are the same as in Fig.~\ref{fig2}.}\label{fig3}
\end{figure}

At the optimal flux bias $n_\phi=n_\phi^*$, $\partial E_{01}/\partial n_\phi$ vanishes and pure dephasing due to first-order flux fluctuations is suppressed. Away from this point, low-frequency flux noise leads to stronger dephasing. Fluctuations of other Hamiltonian parameters, including $I_b$, island charge offsets, and junction critical currents, can also contribute to dephasing~\cite{Yoshihara2006PRL, Van2004PRB}.
The measured ratio $\Gamma_{\varphi F}^{g}/\Gamma_{\varphi E}^{g}$ of the Gaussian FID and echo dephasing rates ranges from $4.5$ to $7.5$, compared with approximately $5$ for a simple $1/f$ noise spectrum~\cite{Yoshihara2006PRL}. Since the FID is more sensitive to low-frequency fluctuations than the echo, we supplement the $1/f$ flux-noise spectrum $S_{n_\phi}(\omega)=A_{n_\phi}/|\omega|$ with an ultraslow component. Here, $\sqrt{A_{n_\phi}}$ denotes the dimensionless amplitude of the normalized flux noise in $n_\phi=\Phi_{\mathrm{ex}}/\Phi_0$.
As shown in Figs.~\ref{fig3}(a)--(c), the BET reproduces the nearly decay-free echo at $n_\phi-n_\phi^*=0$, the Gaussian echo decay at $n_\phi-n_\phi^*=9\times10^{-4}$, and the V-shaped bias dependence of $\Gamma_{\varphi E}^{g}$ and $\Gamma_{\varphi F}^{g}$. The Gaussian decay rates increase with $|\partial E_{01}/\partial n_\phi|$~\cite{Yoshihara2006PRL}, and the ultraslow component improves agreement with the measured FID-to-echo dephasing ratio.
Noise near the qubit transition frequency induces energy relaxation. As shown in Figs.~\ref{fig3}(d) and \ref{fig3}(e), the BET yields an energy-relaxation time $T_1=1.85\,\mu\mathrm{s}$ and an echo coherence time $T_2=3.22\,\mu\mathrm{s}$ at the optimal bias, in agreement with experimental measurements~\cite{Yoshihara2006PRL}. Here, the first-order flux-noise dephasing is suppressed and thus the echo decay is mainly limited by energy relaxation, with $T_2$ approaching $2T_1$.

\begin{figure}[htb]
	\centering
	\includegraphics[width= 8.5 cm]{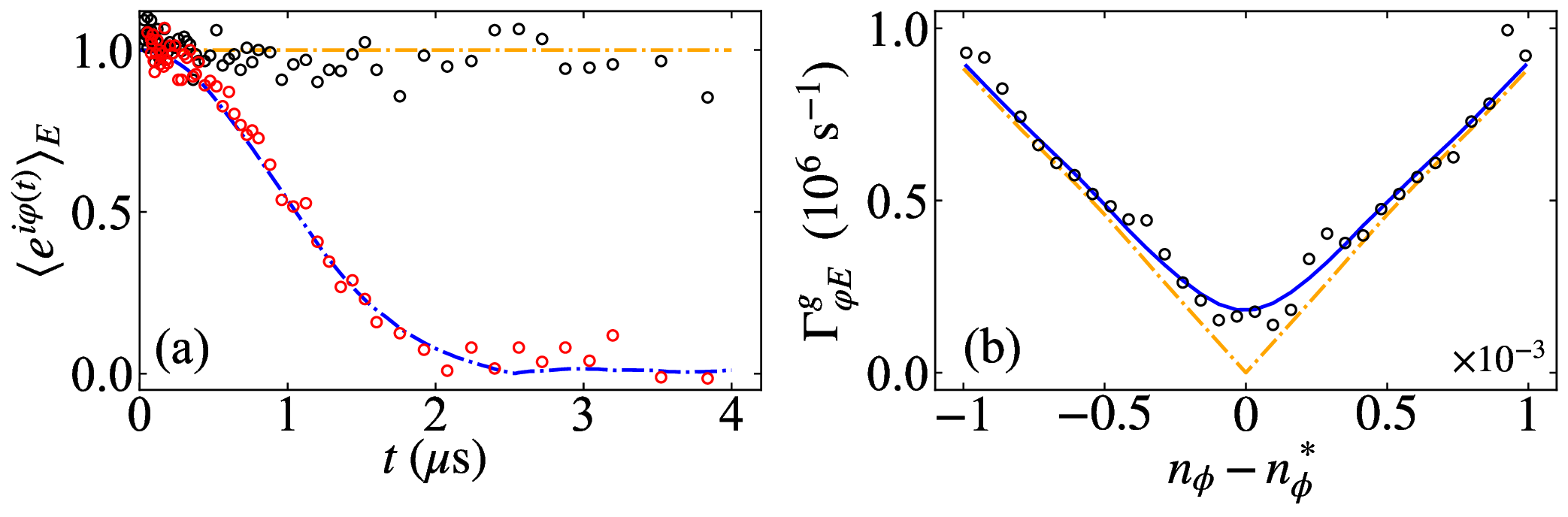}
	\caption{Effects of fluctuations of $n_\phi^*$ on flux-qubit dephasing. The power spectral densities of the noises of $n_\phi^*$ and $n_\phi$ are assumed to be the same. (a) Echo dephasing component at $n_\phi=n_\phi^*$ (black circles and orange dash-dotted line) and $n_\phi-n_\phi^*=9\times10^{-4}$ (red circles and blue dash-dotted line). (b) Gaussian echo dephasing rate $\Gamma_{\varphi E}^g$ vs $n_\phi-n_\phi^*$. The orange dash-dotted line shows the BET result with $n_\phi^*$ noise alone ($R^2=0.908$), while the blue solid line includes additional $\Delta$ noise with relative strength $r_\Delta=0.22$ ($R^2=0.965$). Circles represent experimental data from Ref.~\cite{Yoshihara2006PRL}, while lines show the BET results.
 The other parameters are the same as in Fig.~\ref{fig2}.}\label{fig4}
\end{figure}

The Gaussian decay and its dependence on the flux bias are consistent with $1/f$ flux noise~\cite{Yoshihara2006PRL}. However, similar dephasing can arise from fluctuations of the degeneracy point $n_\phi^*$ due to critical currents or asymmetry of the junction. External flux noise changes $n_\phi$, while these fluctuations shift $n_\phi^*$. Both enter the energy bias through $n_\phi-n_\phi^*$ and couple to the same operator $\sigma_z$, differing only by a sign. For Gaussian fluctuations with identical power spectral densities, they produce the same dephasing dynamics, including the echo envelopes and V-shaped curves of $\Gamma_{\varphi E}^{g}$ shown in Fig.~\ref{fig4}.
To examine whether the experimental data can distinguish these noise sources, we set the external flux noise to zero and consider $n_\phi^*$ fluctuations with the same $1/f$ spectrum $S_{n_\phi}(\omega)=A_{n_\phi}/|\omega|$. Fitting the experimental dephasing data yields $\sqrt{A_{n_\phi}}\simeq9.3\times10^{-7}$, in agreement with the amplitude reported for flux noise in Ref.~\cite{Yoshihara2006PRL}. Thus, the measured dephasing does not uniquely identify the noise source.
In contrast, fluctuations in $\Delta$ couple through $\sigma_x$ rather than $\sigma_z$ and increase the dephasing rate near the optimal bias, as shown in Fig.~\ref{fig4}(b). Including $\Delta$ noise with relative strength $r_\Delta=0.22$, where $r_\Delta$ is the ratio of the noise strength of $\Delta$ to the noise strength of $n_\phi^*$, improves agreement with experiment. The measured dependence on bias therefore disfavors strong fluctuations of $\Delta$ but remains consistent with weaker noise of $\Delta$ and fluctuations of $n_\phi^*$ from critical currents or asymmetry of the junction. Sources of noises which produce the same effective fluctuations in $\epsilon$ through the coupling by $\sigma_z$ can not be uniquely distinguished~\cite{SM}.
%The noise spectra and numerical settings for Figs.~\ref{fig3} and \ref{fig4} are given in the Supplemental Material .

\section{Physical implementation}
The BET with a non-Hermitian Hamiltonian can be implemented on a quantum-computing platform by embedding it into a unitary evolution on an enlarged Hilbert space. We employ a Kraus dilation with postselection to realize the nonunitary propagator~\cite{Nielsen2010Book,Chefles2003PRA,Caban2005PRA,Carlos2020PRA,Schlimgen2022PRR,Hu2020SR}. As illustrated in Fig.~\ref{simulation}(b), this construction requires only one ancillary qubit in addition to the vectorized system register.

For a given random-noise realization, we define the propagator over a time step $\Delta t$ as $K(t)=e^{-iH_\mathrm{eff}(t)\Delta t}$. Choosing $\alpha\geq\|K(t)\|$ and $M(t)=K(t)/\alpha$, where $\|\cdot\|$ denotes the spectral norm, ensures that $M(t)$ can be embedded into a unitary operator. The normalized state conditioned on successful postselection is
\begin{align}
    \tilde{\rho}_\mathrm{S}(t+\Delta t)
    \!\!=\!\!\frac{M(t)\rho_\mathrm{S}(t)M^\dagger(t)}
    {\mathrm{Tr}[M(t)\rho_\mathrm{S}(t)M^\dagger(t)]}
    \!\!=\!\!\frac{K(t)\rho_\mathrm{S}(t)K^\dagger(t)}
    {\mathrm{Tr}[K(t)\rho_\mathrm{S}(t)K^\dagger(t)]}.
\end{align}
Thus, the postselected branch reproduces the normalized evolution generated by the non-Hermitian propagator.

%\deleted{Define $A(t) = \sqrt{I - M(t)M(t)^\dagger}, \, B(t) = \sqrt{I - M(t)^\dagger M(t)}$.
%Thus, $A(t)$ and $B(t)$ are positive semidefinite operators, 
%and we introduce an auxiliary system $\rho_\mathrm{A} = |0\rangle \langle 0|$, and set $U(t) = \begin{pmatrix}
%        M(t), -A(t)\\
%        B(t), M(t)^\dagger
%    \end{pmatrix}$.
%As shown in Fig. \ref{simulation} (d), for the total system, $\rho_\mathrm(0) = |0\rangle_\mathrm{A} \langle 0| \otimes \rho_\mathrm{S}(0)$, 
%when the auxiliary system is $|0\rangle_\mathrm{A} \langle 0| $, we obtain $\rho_\mathrm{S}(t) = M \rho_\mathrm{S}(0) M^\dagger$,
%and the normalized density matrix is given by $\tilde{\rho}_\mathrm{S}(t) = {M(t) \rho_\mathrm{S}(t) M(t)^\dagger}/{\text{tr} (M(t)\rho_\mathrm{S}(t) M(t)^\dagger)} = { K(t) \rho_\mathrm{S}(t) K(t)^\dagger}/{\text{tr} (K(t) \rho_\mathrm{S}(t) K(t)^\dagger)}$.
%The dilation therefore realizes each non-Hermitian trajectory using one additional qubit, independent of the system size.}

We construct the unitary dilation by introducing two positive-semidefinite operators $A(t)=\sqrt{I-M(t)M^\dagger(t)}$ and $B(t)=\sqrt{I-M^\dagger(t)M(t)}$. The corresponding unitary operator acting on the vectorized register and an ancillary qubit is
\begin{align}
    U(t)=
    \begin{pmatrix}
        M(t) & -A(t)\\
        B(t) & M^\dagger(t)
    \end{pmatrix}.
\end{align}
With the ancilla initialized in $|0\rangle_\mathrm{A}$, the joint initial state is $\rho_\mathrm{AS}(0)=|0\rangle_\mathrm{A}\langle0|\otimes\rho_\mathrm{S}(0)$. Applying $U(t)$ and postselecting the ancilla in $|0\rangle_\mathrm{A}$ yields the unnormalized register state $\rho_\mathrm{S}(t) =M(t)\rho_\mathrm{S}(0)M^\dagger(t)$.
Upon normalization, this state reproduces the evolution generated by the non-Hermitian propagator $K(t)$. As illustrated in Fig.~\ref{simulation}(c), the construction requires only one ancillary qubit, independent of the system size. However, the postselection process can introduce additional computational overhead. Alternative approaches based on linear combinations of Hamiltonian simulations or unitaries may offer more favorable scaling of resources \cite{An2023PRL, Zeng2025PRXQuantum}.

\section{Simulation cost}
The requirement of the BET for resources depends on the number of qubits $N_q$, the number of noise components $N_c$ used to represent the environmental spectral density $J(\omega)$, and the number of random-noise realizations $n_p$. For independent baths, each qubit is assigned $N_c$ noise components to describe its interaction with the local bath, requiring $O(N_qN_c)$ noise components per realization. The reduced density matrix is obtained by averaging over $n_p$ random trajectories. The total resource requirement therefore scales as $O(n_pN_qN_c)$, which is linear in each of the three parameters.

The Kraus dilation introduces an additional postselection cost. For an arbitrary normalized input state, choosing $\alpha=\|K\|=\sigma_{\mathrm{max}}(K)$ yields a lower bound on the success probability of postselection $p=\mathrm{Tr}(M\rho M^\dagger) \geq {\sigma_{\mathrm{min}}^2(K)}/ {\sigma_{\mathrm{max}}^2(K)}$,
where $\sigma_{\mathrm{min}}(K)$ and $\sigma_{\mathrm{max}}(K)$ denote the minimum and maximum singular values of $K$. For $N_q$ qubits each coupled to $N_b$ baths, we obtain a lower bound $p\geq e^{-N_qN_b}$~\cite{SM}. The corresponding postselection overhead is therefore bounded by $e^{N_qN_b}$. Therefore, the total resource requirement is bounded by $O\left(n_pN_qN_cN_b e^{N_qN_b}\right)$.

The estimate of the BET resources accounts for random components and postselection overhead, whereas the resource requirement by the HEOM is characterized by the number of auxiliary density operators. For $N_q$ qubits each coupled to $N_b$ baths, with $N_k$ exponential terms in each bath correlation function, the number of auxiliary density operators in the HEOM is given by $I = \sum_{j=0}^{N_\textrm{max}} \binom{j + N_qN_bN_k - 1}{N_qN_bN_k-1} = {(N_\textrm{max} + N_qN_bN_k)!}/{N_\textrm{max}!(N_qN_bN_k)!}$ \cite{Shi2009JCP,Ishizaki2009PNAS}, where $N_{\mathrm{max}}$ is the maximum hierarchy depth. When $N_{\mathrm{max}}$ and $N_qN_bN_k$ are large and of the same order, Stirling's approximation \cite{Herbert1955AMM} shows that $I$ grows exponentially with both quantities. In particular, the number of auxiliary density operators satisfies the upper bound $I=O\left(e^{N_{\mathrm{max}}+N_qN_bN_k}\right)$.
Although the Kraus dilation introduces a postselection overhead bounded by $e^{N_qN_b}$, the BET avoids the large number of auxiliary density operators required by the HEOM.

\section{Discussion and conclusion}
In summary, we develop a finite-temperature BET which represents Gaussian bath by correlated real random noises and reproduces the exact non-Markovian dynamics by ensemble averaging. By extracting transfer tensors from short-time BET dynamics, we extend the convergent simulations to longer times under the finite-time-memory approximation. Applied to a superconducting flux qubit, the BET reproduces low-frequency dephasing and high-frequency energy relaxation, including the characteristic dependence of dephasing on the flux bias. We further show that different microscopic sources of noises can produce undistinguishable dephasing signatures, indicating that the measured dependence on the flux bias determines an effective flux-like noise spectrum but not its unique microscopic origin. Each random trajectory is governed by an effective non-Hermitian Hamiltonian, which can be embedded into a unitary evolution using one ancillary qubit and postselection. Compared with the numerically-exact HEOM, the BET avoids the hierarchy of auxiliary density operators and may require significantly-fewer auxiliary resources when the bath correlation functions require many expansion terms. These results provide a feasible approach to simulating open quantum systems at finite temperatures and analyzing environmental memory effects.

\section{Acknowledgements}We thank valuable discussions with Y.-A. Yan, and critical comments by J.-S. Shao. 
This work was supported by Quantum Science and Technology National Science and Technology Major Project (2023ZD0300200), the National Natural Science Foundation of
China under Grant No.~62461160263, and Guangdong Provincial Quantum Science Strategic Initiative under Grant
No.~GDZX2505004.

\bibliography{QS}

\end{document}